\documentclass[aps,prl,twocolumn,nofootinbib]{revtex4-2}
\usepackage{amsfonts,amsmath,amssymb,mathrsfs}
\usepackage{mathptmx,mathtools,latexsym}
\usepackage{xcolor}
\usepackage[colorlinks=true,linkcolor=blue,citecolor=blue,urlcolor=blue]{hyperref}
\usepackage{orcidlink}

\def\be{\begin{equation}}
\def\ee{\end{equation}}
\def\bea{\begin{eqnarray}}
\def\eea{\end{eqnarray}}
\def\ba{\begin{aligned}}
\def\ea{\end{aligned}}
\def\nn{\nonumber}
\def\p{\partial}

\DeclareSymbolFont{symbols} {OMS}{cmsy}{m}{n}

\begin{document}
\title{Equal-rotating four-charge black holes in five-dimensional $STU-W^2U$ supergravity}

\author{Di Wu\orcidlink{0000-0002-2509-6729}$^{1,2}$}
\email{Contact author: wdcwnu@163.com, d277wu@uwaterloo.ca}
\author{Shuang-Qing Wu\orcidlink{0000-0001-7936-7195}$^1$}
\email{Contact author: sqwu@cwnu.edu.cn}

\affiliation{$^1$School of Physics and Astronomy, China West Normal University,
Nanchong, Sichuan 637002, People's Republic of China \\
$^2$Department of Physics and Astronomy, University of Waterloo, Waterloo, Ontario N2L 3G1, Canada}

\date{\today}
\begin{abstract}
We construct an asymptotically flat family of black holes with two equal rotation parameters and four independent electric charge parameters in five-dimensional $\mathcal N=2$, $STU-W^2U$ supergravity. Under rotation, the charge-induced branch splitting previously described as a Stark-like effect becomes manifest in the spacetime geometry. In a particular extremal scaling limit, two distinct branches exhibit sharply contrasting behaviors: one loses its angular momentum and saturates the BPS mass relation, whereas the other can retain finite angular momentum and has a nonzero mass gap above the BPS bound. For the rotating branch, we derive an exact extremal entropy relation involving all four conserved electric charges and angular momentum, which imposes an upper bound on angular momentum for an extremal horizon with nonzero area. A direct calculation of the Euclidean on-shell action also establishes an exact correspondence between the two branches: the action of either branch is determined by the entropy of the other. These findings provide explicit cases for studying extremal black hole classification, the microscopic origin of black hole entropy, and thermodynamic relations between distinct gravitational solutions.
\end{abstract}
\maketitle

\textit{Introduction.}---Five-dimensional supergravity provides a natural framework for investigating the microscopic origin of black hole entropy in string theory, as exemplified by the rotating BMPV black hole~\cite{PLB379-99,PLB391-93}. Within five-dimensional $\mathcal N=2$ supergravity, different couplings to vector multiplets give rise to distinct scalar geometries and interactions among gauge fields~\cite{NPB242-244,PLB293-94}. A familiar example is the three-charge STU model with the cubic prepotential $\mathcal V=STU=1$, whose solutions include rotating charged black holes, black rings, black lenses, squashed Kaluza-Klein black holes, and black holes in AdS and G\"odel backgrounds~\cite{NPB476-118,PRD54-2612,PRD70-081502,PLB644-192,PLB707-286,JHEP0814059,PRD94-064007,
arXiv1009.3568,PLB726-404,JHEP1103033}. This remarkable diversity of black hole geometries makes five-dimensional $\mathcal N=2$ supergravity a particularly rich setting for investigating how electric charges and rotation govern horizon structure, entropy, and thermodynamics.

Studies of supersymmetric configurations in string theory led to a natural extension of this framework: the $STU-W^2U$ model with the cubic prepotential $\mathcal V=STU-W^2U=1$~\cite{CQG29-085006}. Its additional vector multiplet modifies the scalar geometry and couplings among gauge fields while retaining the STU model as a special sector. Previous studies of nonextremal static four-charge black holes revealed a charge-induced splitting into two solution branches~\cite{JHEP0226252,EPJC86-187}, a phenomenon described as a Stark-like effect in Ref.~\cite{EPJC86-635}. However, the corresponding nonextremal rotating four-charge solutions have remained unknown. Their construction is therefore essential for determining how rotation affects the solution branches, extremal limits, and the relations among entropy, electric charges, and angular momentum.

In this Letter, we construct a family of asymptotically flat rotating black holes with two equal rotation parameters and four independent electric charge parameters in five-dimensional $STU-W^2U$ supergravity, and study their thermodynamic properties. We find that rotation makes this charge-induced splitting manifest in the spacetime geometry. In a particular extremal scaling limit, the two branches exhibit different behaviors: one loses its angular momentum and saturates the BPS mass relation, whereas the other can retain finite angular momentum and obeys an exact extremal entropy relation involving all four electric charges and angular momentum, with an explicit upper bound on the latter. A direct evaluation of the Euclidean on-shell action further establishes an exact correspondence between the two branches, in which the action of either branch is determined by the entropy of the other.

\textit{The Lagrangian}.---The bosonic action of five-dimensional $\mathcal N=2$, $STU-W^2U$ supergravity is given by~\cite{JHEP0226252}
\bea\label{Lnew}
L &=& \frac{1}{16\pi G}\int d^{5}x\bigg\{
 \sqrt{-g}\Big[R -3(\partial\varphi_1)^2 -\alpha(\partial\varphi_2)^2 \nn \\
&& -\frac{(\partial\alpha)^2}{4\alpha(\alpha-1)}
 -\frac{\alpha}{4}\big(e^{-2\varphi_1-2\varphi_2}F_1^2 +e^{-2\varphi_1+2\varphi_2}F_2^2\big) \nn \\
&& -\frac{1}{4}e^{4\varphi_1}F_3^2 -\frac{2\alpha-1}{2}e^{-2\varphi_1}F_4^2
 -\frac{\alpha-1}{2}e^{-2\varphi_1}F_1F_2 \nn \\
&& +\sqrt{\alpha(\alpha-1)}\big(e^{-2\varphi_1-\varphi_2}F_1F_4
 +e^{-2\varphi_1 +\varphi_2}F_2F_4\big)\Big] \nn \\
&&\quad -\frac{1}{4}\varepsilon^{\mu\nu\alpha\beta\lambda}\big(F_{1\mu\nu}F_{2\alpha\beta}
 -F_{4\mu\nu}F_{4\alpha\beta}\big)A_{3\lambda} \bigg\} \, ,
\eea
Here $G$ is the five-dimensional Newton constant, set to unity
henceforth. The two-forms $F_i=dA_i$ ($i=1,\ldots,4$) are the field strengths
of the four $U(1)$ gauge potentials $A_i$, and the scalar fields
$(\varphi_1,\varphi_2,\alpha)$ are related to the coordinates $X^i$ of very special geometry by
\begin{equation}\label{eq:scalar-param}
\begin{aligned}
X^1&=\sqrt\alpha\,e^{\varphi_1+\varphi_2}=S, &
X^2&=\sqrt\alpha\,e^{\varphi_1-\varphi_2}=T,  \\
X^3&=e^{-2\varphi_1}=U, &
X^4&=\sqrt{\alpha-1}\,e^{\varphi_1}=W. \nn
\end{aligned}
\end{equation}

\textit{The equal-rotating four-charge black hole solution}.---The metric and four Abelian gauge potentials take the form
\begin{equation}
\begin{aligned}\label{eq:metric}
 ds^2=\mathcal W\bigg[&-\frac{F}{DZ_3}
 \left(dt+\frac{aH}{2F}\sigma_3\right)^2
 +\frac{r^2}{V}\,dr^2\\
 &+\frac14d\Omega_2^2+\frac{V}{4F}\,\sigma_3^2\bigg],
\end{aligned}
\end{equation}
\begin{equation}
\begin{aligned}\label{eq:gauge-potentials}
A_1={}&\frac{p_1Z_2-p_4q_4}{D}\,dt
+\frac{a(w_1Z_2-w_4q_4)}{2D}\,\sigma_3,\\
A_2={}&\frac{p_2Z_1-p_4q_4}{D}\,dt
+\frac{a(w_2Z_1-w_4q_4)}{2D}\,\sigma_3,\\
A_3={}&\frac{p_3}{Z_3}\,dt
+\frac{aw_3}{2Z_3}\,\sigma_3,\\
A_4={}&\frac{q_4p_2-Z_2p_4}{D}\,dt
+\frac{a(q_4w_2-Z_2w_4)}{2D}\,\sigma_3.
\end{aligned}
\end{equation}
The three scalar fields are
\begin{equation}\label{eq:scalar-solution}
\begin{aligned}
\varphi_1 = \frac16\ln\frac{Z_3^2}{D}, \quad
\varphi_2 = \frac12\ln\frac{Z_2}{Z_1}, \quad
\alpha = \frac{Z_1Z_2}{D}. \nn
\end{aligned}
\end{equation}
Here the angular one-form and the metric on the two-sphere are
\begin{equation}\label{eq:hopf}
\begin{aligned}
\sigma_3=d\psi+\cos\theta\,d\varphi, \qquad
d\Omega_2^2=d\theta^2
+\sin^2\theta\,d\varphi^2, \nn
\end{aligned}
\end{equation}
with $0\leq\theta\leq\pi$, $\varphi\sim\varphi+2\pi$, and
$\psi\sim\psi+4\pi$. The radial functions are
\begin{equation}\label{eq:radial}
\begin{aligned}
Z_i&=r^2+q_i\quad(i=1,2,3), \quad
D =Z_1Z_2-q_4^2,\quad \\
\mathcal W &=(DZ_3)^{1/3}, \quad F=r^2(r^2-2m),\\
V&=F+2ma^2, \quad H=h_2r^2-h_0.
\end{aligned}
\end{equation}
The six seed parameters $(m,a,q_1,q_2,q_3,q_4)$ determine
the mass, equal rotation, and four electric charges. The auxiliary charge coefficients are determined
by the symmetric matrices
\begin{equation}\label{eq:charge-matrices}
\mathbf q=\begin{pmatrix}q_1&q_4\\q_4&q_2\end{pmatrix},\quad
\mathbf p=\begin{pmatrix}p_1&p_4\\p_4&p_2\end{pmatrix},
\end{equation}
with $p_3=\sqrt{q_3(q_3+2m)}$. The coefficients obey
$[\mathbf p,\mathbf q]=0$ and
$\mathbf p^2=\mathbf q^2+2m\mathbf q$.
For distinct eigenvalues of $\mathbf q$, the two matrices can be
simultaneously diagonalized. Defining
\begin{equation}\label{eq:eigenvalues}
\begin{aligned}
\delta&=\sqrt{(q_1-q_2)^2+4q_4^2}, \quad
\lambda_\pm =\frac{q_1+q_2\pm\delta}{2},\\
u_\pm&=\sqrt{\lambda_\pm(\lambda_\pm+2m)}, \nn
\end{aligned}
\end{equation}
where $\lambda_\pm$ are the eigenvalues of $\mathbf q$, we take the
eigenvalues of $\mathbf p$ to be $u_+$ and $\eta u_-$, yielding
\begin{equation}\label{eq:branches}
\mathbf p_\eta=\frac{u_+}{\delta}(\mathbf q-\lambda_-\mathbf1)
+\eta\frac{u_-}{\delta}(\lambda_+\mathbf1-\mathbf q),
\quad \eta=\pm1.
\end{equation}
Here $\eta=\pm1$ labels the two solution branches through the
sign of the second eigenvalue of $\mathbf p$. Equation~(\ref{eq:branches}) assumes $\delta>0$. At $\delta=0$,
the $\eta=+1$ branch has a continuous limit, while the $\eta=-1$ branch requires a choice of eigenbasis.
Defining $\mathcal Q=\det\mathbf q$ and
$P=\det\mathbf p=\eta u_+u_-$, the rotation coefficients are
\begin{equation}\label{eq:rotation-coeffs}
\begin{aligned}
h_0&=\sqrt{2m\mathcal Q q_3}, \quad
h_2=\frac{\mathcal Q q_3-Pp_3}{h_0},\\
w_1&=\frac{p_3(p_2q_1-p_4q_4)}{h_0}
-\frac{q_3(p_1q_2-p_4q_4)}{h_0},\\
w_2&=\frac{p_3(p_1q_2-p_4q_4)}{h_0}
-\frac{q_3(p_2q_1-p_4q_4)}{h_0},\\
w_3&=\frac{Pq_3-\mathcal Q p_3}{h_0}, \quad
w_4=\frac{(p_3+q_3)(q_4p_1-q_1p_4)}{h_0}.
\end{aligned}
\end{equation}

The metric~(\ref{eq:metric}) is adapted to a timelike reduction,
$ds^2=-e^{2\mathsf U}(dt+\omega)^2+e^{-\mathsf U}ds_4^2$,
with $e^{2\mathsf U}=F/\mathcal W^2$ and
$\omega=aH\sigma_3/(2F)$, where $\mathsf U$ is the reduction
scalar and $\omega$ is the rotation one-form governing the time
fibration. In the region $F>0$, the four-dimensional Einstein-frame base is
\begin{equation}\label{eq:timelike-base}
 ds_4^2=\sqrt F\left(\frac{r^2}{V}dr^2+\frac14d\Omega_2^2
 +\frac{V}{4F}\sigma_3^2\right).
\end{equation}
To express the coefficient of $\sigma_3^2$ in the full five-dimensional
metric, we introduce the function $B=DZ_3+a^2(2mZ_3-w_3^2)$, which satisfies
\begin{equation}\label{eq:horizon-identity}
 FB=DZ_3 V-a^2H^2.
\end{equation}
It follows that $g_{\psi\psi}=B/(4\mathcal W^2)$ and that the
apparent poles at $F=0$ cancel in the full five-dimensional metric. The two branches share the same base and
warp factor at fixed seed parameters $(m,a,q_i)$, with the base
depending only on $m$ and $a$. Their geometrical distinction under
rotation arises from the time fibration governed by $H$.
From the definitions of $H$ and $B$, we obtain
\begin{equation}\label{eq:branch-metric-difference}
\begin{aligned}
H_{\eta=+1}-H_{\eta=-1}&=-\frac{2r^2u_+u_-p_3}{h_0},\\
B_{\eta=+1}-B_{\eta=-1}&=\frac{2a^2}{m}u_+u_-p_3.
\end{aligned}
\end{equation}
The branch-independent function $V$ gives the same horizon
locations, while the difference in $B$ generally leads to different horizon areas. The charge-induced black hole splitting,
previously described as a Stark-like effect in static solutions~\cite{EPJC86-635},
thus extends to the spacetime geometry itself when rotation is introduced.
In the static limit $a=0$, the two branches have identical metrics,
while their gauge fields and physical charges can differ.

Both branches share the same scalar profiles at fixed seed parameters.
The fourth charge parameter $q_4$ leaves a distinctive imprint on $\alpha$:
\begin{equation}\label{eq:scalar-charge-profile}
\alpha-1=\frac{q_4^2}{D},\qquad
\frac{d\alpha}{d(r^2)}=-\frac{q_4^2(Z_1+Z_2)}{D^2}.
\end{equation}
For positive-definite $\mathbf q$, $\alpha$ approaches
$\alpha_\infty=1$ monotonically, decreasing strictly when
$q_4\ne0$. The scalar deformation persists at $a=0$ but
vanishes when $q_4=0$; the scalar profiles do not explicitly
depend on rotation.

Setting $q_4=0$ in the $\eta=+1$ branch gives $A_4=0$ and
$\alpha=1$, recovering the general three-charge equal-rotating
STU black hole~\cite{NPB476-118,PRD54-2612}. Setting $a=0$
recovers the four-charge static solution~\cite{JHEP0226252},
whose geometry retains its dependence on the fourth charge
parameter $q_4$ through $D$. The End Matter also presents two
extensions of this equal-rotating four-charge solution: one with
AdS asymptotics and the other with squashed Kaluza-Klein horizons.
For positive-definite $\mathbf q$, $q_3>0$, and regular horizons,
both branches have exterior regions free of closed causal curves;
the proof is given in the End Matter.

\textit{Thermodynamics}.---The outer horizon is the largest root
of $V(r)=0$, located at
$r_+^2=m+\sqrt{m^2-2ma^2}$ for nonextremal black holes
($m>2a^2$). Using Eq.~(\ref{eq:horizon-identity}), we obtain the
angular velocity, Bekenstein-Hawking entropy, and Hawking temperature
\begin{equation}\label{eq:horizon-thermo}
\begin{aligned}
\Omega&=\frac{2aH_+}{B_+},\quad
S=\frac{\pi^2}{2}\sqrt{B_+}, \quad
T =\frac{\sqrt{m^2-2ma^2}}{\pi\sqrt{B_+}},
\end{aligned}
\end{equation}
where the subscript $+$ denotes evaluation at $r=r_+$.
A spatial horizon section has metric
\begin{equation}\label{eq:horizon-spatial}
ds_{\mathcal H_+}^2=\frac{\mathcal W_+}{4}d\Omega_2^2
+\frac{B_+}{4\mathcal W_+^2}\sigma_3^2,
\end{equation}
with area $A_+=2\pi^2\sqrt{B_+}$. The ratio $B_+/\mathcal W_+^3$ measures the relative
deformation of the Hopf fiber.
Equation~(\ref{eq:horizon-identity}) gives $B_+=H_+^2/(2m)$
for a nondegenerate horizon, with the static case obtained by continuity.
In addition, the simple combination
\begin{equation}\label{eq:ts-product}
TS=\frac{\pi}{2}\sqrt{m^2-2ma^2}
\end{equation}
is independent of the charge parameters at fixed $m,a$, although
$S$ and $T$ separately depend on the charge branch through $B_+$.

The ADM mass, angular momentum, and electric charges are
\bea\label{eq:conserved-quantities}
M&=&\frac{\pi}{4}(3m+q_1+q_2+q_3),\nn \\
J&=&\frac{\pi ah_2}{4}
=\frac{\pi a}{4\sqrt{2m}}\bigg[
  \sqrt{q_3(q_1q_2-q_4^2)}\nn \\
&&-\eta\sqrt{q_3+2m}\,
\sqrt{(q_1+2m)(q_2+2m)-q_4^2}\bigg], \nn \\
Q_i&=&\frac{\pi p_i}{4}\quad(i=1,\ldots,4).
\eea
Within each branch, the two angular momenta associated with the
equal rotation parameters satisfy $J_1=J_2=J$; their values
generally differ between branches. The angular velocity $\Omega$ is
normalized along the Hopf fiber. The mass and angular momentum
follow from the asymptotic behavior
$g_{tt}=-1+(2m+2\sum_{i=1}^3q_i/3)/r^2+O(r^{-4})$ and
$g_{t\psi}=-ah_2/(2r^2)+O(r^{-4})$.
The four physical electric charges are locally independent,  as the relations
between the charge matrices $\mathbf{p}$ and $\mathbf{q}$ are invertible at
fixed $m$.

In the gauge where $A_i$ vanish at infinity, the electric
potentials are contractions with the horizon generator
$\chi=\partial_t+\Omega\partial_\psi$, namely
$\Phi_i=(\chi^\mu A_{i\mu})_+$. They therefore receive a
contribution from the angular components
of the four gauge potentials. Using the coefficients $w_i$
defined in Eq.~(\ref{eq:rotation-coeffs}), we introduce
$\widehat p_i=p_i+a\Omega w_i/2$ ($i=1,\ldots,4$).
The electric potentials are
\begin{equation}\label{eq:horizon-potentials}
\begin{aligned}
\Phi_1&=\frac{\widehat p_1 Z_{2+}-\widehat p_4 q_4}{D_+}, \quad
\Phi_2=\frac{\widehat p_2 Z_{1+}-\widehat p_4 q_4}{D_+},\\
\Phi_3&=\frac{\widehat p_3}{Z_{3+}}, \quad
\Phi_4=\frac{q_4\widehat p_2-Z_{2+}\widehat p_4}{D_+}.
\end{aligned}
\end{equation}
Both branches obey the first law and Smarr relation,
\begin{align}
dM&=T\,dS+\Omega\,dJ
+\sum_{i=1}^{3}\Phi_i\,dQ_i-2\Phi_4\,dQ_4, \label{eq:thermo-first-law} \\
M&=\frac32 TS+\frac32\Omega J
+\sum_{i=1}^{3}\Phi_iQ_i-2\Phi_4Q_4. \label{eq:thermo-smarr}
\end{align}
The coefficient of the fourth charge follows from the normalization of
$A_4$ in the action. In particular, the fourth electric work term
is $-2\Phi_4\,dQ_4$, while the other three are $\Phi_i\,dQ_i$.
The first law holds under variations of all six parameters
$(m,a,q_i)$ within either branch, at fixed asymptotic scalar
moduli. The Smarr relation follows from the five-dimensional
weights $[m]=[q_i]=[M]=[Q_i]=L^2$ and
$[a]=L$, $[S]=[J]=L^3$.

\textit{Extremal limits}.---At finite $m$, the condition that the horizon function $V$ have a double root gives $m=2a^2$ and
$r_0^2=m$, corresponding to a degenerate horizon with vanishing
Hawking temperature. Another zero-temperature limit is reached
as $m\to0^+$: the horizon radius shrinks to zero while the
electric charges can sustain a finite horizon area. Here we focus
on the latter limit, taking $a=k\sqrt m$, where the dimensionless
parameter $k$ controls the residual rotation and satisfies
$0\leq k^2<1/2$. We keep the seed charge parameters $q_i$
fixed, with positive-definite $\mathbf q$ and $q_3>0$.

Define $C=(q_1q_2-q_4^2)q_3>0$. In this scaling,
$F,V\to r^4$, while $ah_0\to0$ and
$ah_2\to k(1-\eta)\sqrt{C/2}$. The common four-dimensional base
becomes flat, and the limiting five-dimensional metrics take the unified form
\begin{equation}\label{eq:extremal-metric}
\begin{aligned}
 ds_{\eta,\mathrm{ext}}^2&=-f^{-2}(dt+\omega_\eta)^2+f\,ds_{\mathbb R^4}^2,\\
 ds_{\mathbb R^4}^2&=dr^2+\frac{r^2}{4}(d\Omega_2^2+\sigma_3^2),\\
 f&=\frac{\mathcal W}{r^2},\quad \omega_+=0,\quad
 \omega_-=\frac{k\sqrt{2C}}{2r^2}\sigma_3.
\end{aligned}
\end{equation}
Here $f$ is the common charge-dependent warp factor and $\omega_\pm$
are the rotation one-forms of the $\eta=\pm1$ branches.
The time fibrations fix $J=\pi ah_2/4$; the limiting angular
momenta and entropies are
\begin{equation}\label{eq:branch-extrema}
\begin{aligned}
\eta=+1:\quad &J\to0,\quad
S\to\frac{\pi^2}{2}\sqrt C,\\
\eta=-1:\quad &J\to\frac{\pi k}{4}\sqrt{2C},\quad
S\to\frac{\pi^2}{2}\sqrt{C(1-2k^2)}.
\end{aligned}
\end{equation}
For the rotating branch, expressing the extremal entropy
directly in terms of its angular momentum gives
\begin{equation}\label{eq:extremal-entropy-J}
S^2=\frac{\pi^4}{4}C-4\pi^2J^2.
\end{equation}

The entropy relations can be expressed in terms of the
conserved electric charges. Using the physical charge matrix
$\mathbf Q=\pi\mathbf p/4$,
$P\to\eta(q_1q_2-q_4^2)$, and
$Q_3\to\pi q_3/4$, we obtain
\begin{equation}\label{eq:physical-entropy}
\begin{aligned}
S_{+,\mathrm{ext}}^2&=16\pi Q_3(Q_1Q_2-Q_4^2),\\
S_{-,\mathrm{ext}}^2&=16\pi Q_3(Q_4^2-Q_1Q_2)
-4\pi^2J^2.
\end{aligned}
\end{equation}
These relations distinguish the two extremal branches by
the sign of the determinant of the physical charge matrix,
$\det\mathbf Q=Q_1Q_2-Q_4^2$: positive for the $\eta=+1$
branch and negative for the $\eta=-1$ branch. The former
has vanishing extremal angular momentum and an entropy fixed
by its electric charges. In the latter, finite angular momentum
reduces the entropy through a negative quadratic contribution.
A nonzero extremal horizon area in this branch thus requires
\begin{equation}\label{eq:physical-J-bound}
J^2<\frac{4}{\pi}Q_3(Q_4^2-Q_1Q_2).
\end{equation}
The fourth electric charge therefore enters both the
extremal entropy and the bound on angular momentum through the
charge determinant.

For the asymptotic scalar values
$(S,T,U,W)_\infty=(1,1,1,0)$, the extremal mass relations
are governed by the eigenvalues of the seed charge matrix $\mathbf q$:
\begin{equation}\label{eq:bps-gap}
M-(Q_1+Q_2+Q_3)\to
\begin{cases}
0,&\eta=+1,\\
\pi\lambda_-/2,&\eta=-1.
\end{cases}
\end{equation}
The $\eta=+1$ branch saturates the BPS mass relation and
reduces to the known static four-charge BPS solution~\cite{JHEP0226252},
up to constant gauge shifts. In contrast, the $\eta=-1$ branch
retains a strictly positive mass gap determined by the smaller
eigenvalue $\lambda_-$ of the original charge matrix $\mathbf q$. Unlike the rotating branch's
entropy, this mass gap is independent of $k$.
The fourth charge modifies the extremal entropy through the
charge determinant but does not enter the linear BPS mass
combination $Q_1+Q_2+Q_3$.

The distinct extremal time fibrations also determine the horizon
geometry. From Eq.~(\ref{eq:extremal-metric}), the spatial horizon
section at $r=0$ has metric
\begin{equation}\label{eq:horizon-section}
ds_{\mathcal H}^2=\frac{C^{1/3}}{4}
\left(d\Omega_2^2+\beta_\eta\sigma_3^2\right),
\end{equation}
where $\beta_+=1$ and $\beta_-=1-2k^2$.
The $\eta=+1$ branch has a round three-sphere horizon,
whereas the rotating $\eta=-1$ branch has a deformed
three-sphere whose Hopf fiber contracts by a factor of
$\sqrt{1-2k^2}$ while the two-sphere base radius remains
$C^{1/6}/2$. At $k=0$ both horizon sections are round;
as $k^2\to1/2$ the rotating branch approaches an endpoint of zero area. For $k\ne0$, the near-horizon geometry of the $\eta=-1$ branch is a
nontrivial $U(1)$ fibration over $AdS_2\times S^2$,
whose explicit metric is given in the End Matter.

\textit{Euclidean action and cross-branch correspondence}.---
Beyond their contrasting extremal properties, the two solution
branches exhibit an exact thermodynamic connection at nonzero
temperature. To investigate it, we evaluate their Euclidean on-shell
actions, following the approach used in related studies of black hole
thermodynamics~\cite{JHEP0919079}. Defining $\tau=1/T$ and
$\mathcal U=\sum_{i=1}^3\Phi_iQ_i-2\Phi_4Q_4$, the direct
evaluation (see End Matter), including the gravitational boundary
term~\cite{PRL28-1082,PRD15-2752} with subtraction of the flat spacetime contribution
and gauge potentials regular at the horizon, gives, for either branch,
\begin{equation}\label{eq:euclidean-action-new}
 I=\frac{\tau}{3}(M-\mathcal U)
 =\frac12(S+\tau\Omega J).
\end{equation}
For the branch comparison, define
$H^{(\pm)}=H(r_+)|_{\eta=\pm1}$ and
$\nu=\sqrt{1-2a^2/m}$. The signs in $H^{(\pm)}$, $B^{(\pm)}$,
$I_\pm$, and $S_\pm$ label the solution branches; $r_+$ denotes
the outer horizon. From the definitions of $H$ and $r_+$,
together with Eq.~(\ref{eq:horizon-identity}), we obtain
\begin{equation}\label{eq:action-branch-identities}
\begin{aligned}
 H^{(+)}+H^{(-)}&=-h_0(1-\nu),\\
 B^{(\pm)}(r_+)&=\frac{[H^{(\pm)}]^2}{2m},
\end{aligned}
\end{equation}
In the regular positive-definite charge sector,
$H^{(+)}<0<H^{(-)}$, so the branch entropies are proportional
to $|H^{(\pm)}|$. Together with the formula for the angular velocity,
these identities yield
\begin{align}
 \frac{I_+}{S_+}
 &=\frac{1}{2\nu}\left[1+\frac{(1-\nu)h_0}{H^{(+)}}\right]
 =-\frac{H^{(-)}}{2\nu H^{(+)}}
 =\frac{S_-}{2\nu S_+},\label{eq:action-crossbranch-ratio}\\
 \frac{I_-}{S_-}
 &=\frac{1}{2\nu}\left[1+\frac{(1-\nu)h_0}{H^{(-)}}\right]
 =-\frac{H^{(+)}}{2\nu H^{(-)}}
 =\frac{S_+}{2\nu S_-}.\label{eq:action-crossbranch-ratio-minus}
\end{align}
Consequently, the exact cross-branch correspondence is
\begin{equation}\label{eq:cross-branch-action-entropy}
 I_+=\frac{S_-}{2\nu},\qquad
 I_-=\frac{S_+}{2\nu}.
\end{equation}
The combination of the entropy and rotational contribution in one
branch in Eq.~(\ref{eq:euclidean-action-new}) determines the entropy
of the opposite branch through the common factor $\nu$. This exact
correspondence holds at common seed parameters $(m,a,q_i)$.

\textit{Conclusions}.---We have constructed a new family of asymptotically flat, equal-rotating black hole solutions with four locally independent electric charges in five-dimensional $STU-W^2U$ supergravity, and systematically studied their thermodynamics. At fixed seed parameters, the two branches share a common four-dimensional base and warp factor, with distinct time fibrations encoding the charge-induced splitting of the spacetime geometry. In the extremal scaling, the base becomes flat and the two branches exhibit strikingly different behaviors. In the $\eta=+1$ branch, the angular momentum vanishes and the BPS mass relation is saturated. The $\eta=-1$ branch can retain finite angular momentum and has a nonzero gap above the BPS mass combination. In particular, its extremal entropy is determined jointly by all four electric charges and the angular momentum, imposing an explicit upper bound on the latter for an extremal black hole with finite horizon area. These results reveal how the structure of the charge matrix governs the distinct extremal mass, entropy, and rotational properties of the two branches.

Beyond their distinct extremal behaviors, the two solution branches exhibit an exact cross-branch correspondence between their Euclidean on-shell actions and horizon entropies: the action of either branch is determined by the entropy of the other. This result connects black hole branches with distinct geometries and physical properties, and its underlying mechanism remains to be understood.

These findings raise several concrete questions for further study. First, the extremal near-horizon geometry obtained here for the $\eta=-1$ branch allows a Kerr/CFT analysis: computing the central charge and Frolov-Thorne temperature would test whether the Cardy formula reproduces its extremal entropy and clarify the role of the fourth charge in its microscopic description. Second, the distinct extremal mass relations and charge structures of the two branches provide explicit systems in which to investigate their differences through scalar geometry, charge invariants, and the classification of extremal black holes. The correspondence between actions and entropies likewise calls for an explanation in terms of the underlying algebraic structure and the action itself. Finally, the End Matter presents equal-rotating four-charge extensions with AdS asymptotics and squashed Kaluza-Klein horizons, providing a basis for exploring the role of boundary conditions. Their conserved charges and thermodynamics merit further study. Further four-charge solutions with a single nonzero rotation parameter or two unequal rotation parameters, in both asymptotically flat and AdS settings, remain to be constructed. Thus, beyond constructing a new family of four-charge rotating black hole solutions and uncovering their distinctive extremal properties and thermodynamic connections between branches, this work provides concrete systems and tests for the classification of extremal black holes, the microscopic origin of black hole entropy, and the semiclassical thermodynamics of gravity with multiple solution branches.

\textit{Acknowledgments}---
This work is supported by the National Natural Science Foundation of China (NSFC) under Grant Nos.~12675077, 12375053; by the China Scholarship Council (CSC); and by the Sichuan Science and Technology Program under Grant No.~2026NSFSC0021.

\twocolumngrid
\setcounter{equation}{0}
\renewcommand{\theequation}{A\arabic{equation}}
\renewcommand{\theHequation}{A.\arabic{equation}}
\setcounter{table}{0}
\renewcommand{\thetable}{A\arabic{table}}
\renewcommand{\theHtable}{A.\arabic{table}}

\onecolumngrid
\begin{center}
{\large\bfseries End Matter}
\end{center}
\twocolumngrid

\textit{Exterior causal structure}.---The causal
structure of the rotating black hole solutions constructed above
can be examined directly from the metric. Expanding Eq.~(\ref{eq:metric})
with the aid of Eq.~(\ref{eq:horizon-identity}) gives
\begin{equation}\label{eq:ctc-criterion}
 g_{\psi\psi}=\frac{B}{4\mathcal W^2},\qquad
 g^{tt}=-\frac{B}{\mathcal W V}.
\end{equation}
For positive-definite $\mathbf q$ and $q_3>0$, the functions
$D$, $Z_3$, and $\mathcal W$ are positive for $r\geq0$.
For a nonextremal black hole with a regular outer horizon
($B_+>0$), the function $B$ increases monotonically:
\begin{equation}\label{eq:ctc-monotonic}
\frac{dB}{d(r^2)}
=(Z_1+Z_2)Z_3+D+2ma^2>0.
\end{equation}
Consequently, $B(r)\geq B_+>0$ for $r\geq r_+$.
Since $V(r)>0$ for $r>r_+$, Eq.~(\ref{eq:ctc-criterion})
gives $g^{tt}<0$ everywhere in the exterior. The coordinate
$t$ thus has an everywhere timelike gradient and defines a
time function. This establishes the \emph{absence of closed
timelike curves (CTCs)}, and indeed of all closed causal curves,
throughout the exterior domain of both charge branches.

From the extremal metric~(\ref{eq:extremal-metric}), the
positivity of $B$ throughout $r\geq0$ follows from
\begin{equation}\label{eq:extremal-B-positive}
\begin{aligned}
B^{(+)}&=DZ_3>0,\\
B^{(-)}&=DZ_3-2k^2C
\geq C(1-2k^2)>0.
\end{aligned}
\end{equation}
Together with $V=r^4>0$ for $r>0$,
Eq.~(\ref{eq:ctc-criterion}) gives $g^{tt}<0$ and establishes
the absence of exterior closed causal curves for both branches
throughout $0\leq k^2<1/2$. At $k^2=1/2$, the rotating branch
reaches the endpoint at which its horizon area vanishes.

\textit{Extremal near-horizon geometry}.---
In the scaling limit $m\to0$, $a=k\sqrt m$, the $\eta=-1$
near-horizon metric follows from Eq.~(\ref{eq:extremal-metric}) by setting
$r^2=\epsilon\rho$ and $t=\hat t/\epsilon$:
\begin{equation}\label{eq:nh-metric}
\begin{aligned}
ds_{\mathrm{NH}}^2={}&
-\frac{\mathcal W_0}{B_0}\rho^2\,d\hat t^2
+\frac{\mathcal W_0}{4\rho^2}\,d\rho^2
+\frac{\mathcal W_0}{4}\,d\Omega_2^2\\
&+\frac{B_0}{4\mathcal W_0^2}
\left(\sigma_3-\frac{2k\sqrt{2C}}{B_0}
\rho\,d\hat t\right)^2,
\end{aligned}
\end{equation}
where $\mathcal W_0=C^{1/3}$ and $B_0=C(1-2k^2)$.
At $k=0$, the fibration untwists and the geometry reduces to
$AdS_2\times S^3$.

\textit{On-shell Euclidean action of the two branches}.---
Set $y=r^2$ and write
$A_i=c_i(y)dt+v_i(y)\sigma_3$. The grand-canonical Euclidean
action consists of the bulk action in Eq.~(\ref{Lnew}), the
Gibbons-Hawking-York term, and the subtraction of the flat spacetime reference term.
The four gauge potentials are chosen in gauges regular at the horizon,
with $\chi^\mu A_{i\mu}=0$ on the bolt. The constant shift of
$A_3$ requires explicit treatment because $A_3$ enters the
Chern-Simons coupling: in particular,
$A_3\mapsto A_3-\Phi_3dt$ produces the contribution
\begin{equation}\label{eq:cs-shift-new}
 \frac{\Delta I_{\rm CS}}{\tau}
 =\pi\Phi_3\left(v_1v_2-v_4^2\right)_{y_+}.
\end{equation}
The term involving the fourth gauge field in this expression follows directly from the
coupling $-(F_1\wedge F_2-F_4\wedge F_4)\wedge A_3$.

For the reduction of the bulk integral, let $G_i=-\partial
\mathcal L_{\rm kin}/\partial F_i$ be the gauge-field displacement
three-forms, where $\mathcal L_{\rm kin}$ is the gauge-field kinetic
Lagrangian form, with the common factor $1/(16\pi)$ omitted.
Their field equations are
\begin{align}
 dG_1&=-F_3\wedge F_2,\quad dG_2=-F_3\wedge F_1,\nonumber\\
 dG_3&=-F_1\wedge F_2+F_4\wedge F_4,\quad
 dG_4=2F_3\wedge F_4.
\end{align}
Together with the Einstein trace, they give
\begin{align}
 \mathcal L_{\rm on\!-shell}
 &=-\frac13d\!\Biggl[\sum_i A_i\wedge G_i
 +A_1\wedge A_3\wedge F_2\nonumber\\[-2pt]
 &\quad+A_2\wedge A_3\wedge F_1
 -2A_4\wedge A_3\wedge F_4\Biggr].
 \label{eq:onshell-exact-new}
\end{align}
Including the Chern-Simons shift in Eq.~(\ref{eq:cs-shift-new}),
the regular bolt gives no boundary contribution. The four
asymptotic fluxes are $(Q_1,Q_2,Q_3,-2Q_4)$, giving
\begin{equation}\label{eq:bulk-ghy-new}
 \frac{I_{\rm bulk}}{\tau}=-\frac{\mathcal U}{3},\qquad
 \frac{I_{\rm GHY}-I_{\rm GHY}^{\rm flat}}{\tau}=\frac M3.
\end{equation}
For example, the latter follows from
\begin{equation}
 \frac{I_{\rm GHY}-I_{\rm GHY}^{\rm flat}}{\tau}
 =\frac\pi4\lim_{y\to\infty}
 \left(3\sqrt V-V'-V\frac{\mathcal W'}{\mathcal W}\right),
\end{equation}
where a prime denotes $d/dy$. Equations~(\ref{eq:bulk-ghy-new})
and (\ref{eq:thermo-smarr}) yield Eq.~(\ref{eq:euclidean-action-new}).

\textit{Equal-rotating four-charge AdS extension}.---The gauged
extension is obtained by modifying the radial metric coefficient
and adding a $dt^2$ term to Eq.~(\ref{eq:metric}).
In the gauged theory, let $g_0=1/\ell$ denote the
coupling constant, where $\ell$ is the AdS radius, and add the
scalar potential
\begin{equation}\label{eq:gauged-potential}
 \mathcal L_{\rm pot}=-2g_0^2\bigl[e^{2\varphi_1}
 +\sqrt\alpha\,e^{-\varphi_1}
 (e^{\varphi_2}+e^{-\varphi_2})\bigr]
\end{equation}
to the scalar Lagrangian density in Eq.~(\ref{Lnew}),
inside its common $\sqrt{-g}$ factor~\cite{JHEP0226252}.
The equal-rotating AdS metric is
\begin{equation}\label{eq:ads-metric}
\begin{aligned}
 ds_{\rm AdS}^2=\mathcal W\bigg[&-\frac{F}{DZ_3}
 \left(dt+\frac{aH}{2F}\sigma_3\right)^2
 +\frac{r^2}{V_{g_0}}\,dr^2\\
 &+\frac14d\Omega_2^2
 +\frac{V}{4F}\,\sigma_3^2-g_0^2dt^2\bigg],
\end{aligned}
\end{equation}
where
\begin{equation}\label{eq:ads-radial}
 V_{g_0}=V+g_0^2B.
\end{equation}
The four gauge potentials, scalar fields, and auxiliary
coefficients retain the expressions given above. The
ungauged metric is recovered at $g_0=0$, while $a=0$
recovers the static AdS extension of Ref.~\cite{JHEP0226252}.

\textit{Equal-rotating four-charge squashed Kaluza-Klein extension}.---
Applying the squashing transformation used for five-dimensional
rotating black holes and the static four-charge solution
\cite{NPB756-86,EPJC86-635,JHEP0226252}, the metric takes the form
\begin{equation}\label{eq:squashed-metric}
\begin{aligned}
 ds_{\rm sq}^2=\mathcal W\bigg[&-\frac{F}{DZ_3}
 \left(dt+\frac{aH}{2F}\sigma_3\right)^2
 +\frac{r^2K^2}{V}\,dr^2\\
 &+\frac K4d\Omega_2^2
 +\frac{V}{4F}\,\sigma_3^2\bigg],
\end{aligned}
\end{equation}
with
\begin{equation}\label{eq:squashing-function}
 K(r)=\frac{V(r_\infty)}{(r_\infty^2-r^2)^2},
 \qquad r_+<r<r_\infty.
\end{equation}
The gauge potentials and scalar fields are unchanged.
The parameter $r_\infty$ specifies the Kaluza-Klein
spatial infinity; setting $a=0$ gives the static squashing
transformation of Refs.~\cite{JHEP0226252,EPJC86-635}.
The conserved charges and thermodynamics of these two
extensions will be investigated separately.


\begin{thebibliography}{99}

\def\CQG{Class. Quantum Grav.\,}
\def\JHEP{J. High Energy Phys.\,}
\def\PRD{Phys. Rev. D\,}
\def\PRL{Phys. Rev. Lett.\,}
\def\NPB{Nucl. Phys. B\,}
\def\PLB{Phys. Lett. B\,}
\def\EPJC{Eur. Phys. J. C\,}

\bibitem{PLB379-99}
A. Strominger and C. Vafa,
Microscopic origin of the Bekenstein-Hawking entropy,
\href{https://doi.org/10.1016/0370-2693(96)00345-0}
{\PLB \textbf{379}, 99 (1996)}.

\bibitem{PLB391-93}
J.C. Breckenridge, R.C. Myers, A.W. Peet, and C. Vafa,
D-branes and spinning black holes,
\href{https://doi.org/10.1016/S0370-2693(96)01460-8}
{\PLB \textbf{391}, 93 (1997)}.

\bibitem{NPB242-244}
M. G\"unaydin, G. Sierra, and P.K. Townsend,
The geometry of $N=2$ Maxwell-Einstein supergravity and Jordan algebras,
\href{https://doi.org/10.1016/0550-3213(84)90142-1}
{\NPB \textbf{242}, 244 (1984)}.

\bibitem{PLB293-94}
B. de Wit and A. Van Proeyen,
Broken sigma-model isometries in very special geometry,
\href{https://doi.org/10.1016/0370-2693(92)91485-R}
{\PLB \textbf{293}, 94 (1992)}.

\bibitem{NPB476-118}
M. Cveti\v{c} and D. Youm,
General rotating five-dimensional black holes of toroidally compactified heterotic string,
\href{https://doi.org/10.1016/0550-3213(96)00355-0}
{\NPB \textbf{476}, 118 (1996)}.

\bibitem{PRD54-2612}
M. Cveti\v{c} and D. Youm,
Entropy of nonextreme charged rotating black holes in string theory,
\href{https://doi.org/10.1103/PhysRevD.54.2612}
{\PRD \textbf{54}, 2612 (1996)}.

\bibitem{PRD70-081502}
M. Cveti\v{c}, H. L\"u, and C.N. Pope,
Charged rotating black holes in five dimensional $U(1)^3$ gauged $\mathcal{N}=2$ supergravity,
\href{https://doi.org/10.1103/PhysRevD.70.081502}
{\PRD \textbf{70}, 081502(R) (2004)}.

\bibitem{PLB644-192}
Z.-W. Chong, M. Cveti\v{c}, H. L\"u, and C.N. Pope,
Non-extremal rotating black holes in five-dimensional gauged supergravity,
\href{https://doi.org/10.1016/j.physletb.2006.11.012}
{\PLB \textbf{644}, 192 (2007)}.

\bibitem{PLB707-286}
S.-Q. Wu,
General nonextremal rotating charged AdS black holes in five-dimensional $U(1)^3$ gauged supergravity:
A simple construction method,
\href{https://doi.org/10.1016/j.physletb.2011.12.031}
{\PLB \textbf{707}, 286 (2012)}.

\bibitem{JHEP0814059}
A. Feldman and A.A. Pomeransky,
General triple charged black ring solution in supergravity,
\href{https://doi.org/10.1007/JHEP08(2014)059}
{\JHEP \textbf{08} (2014) 059}.

\bibitem{PRD94-064007}
H.K. Kunduri and J. Lucietti,
Black lenses in string theory,
\href{https://doi.org/10.1103/PhysRevD.94.064007}
{\PRD \textbf{94}, 064007 (2016)}.

\bibitem{arXiv1009.3568}
S. Tomizawa,
Compactified black holes in five-dimensional $U(1)^3$ ungauged supergravity,
\href{https://arxiv.org/abs/1009.3568}
{arXiv:1009.3568}.

\bibitem{PLB726-404}
S.-Q. Wu, D. Wen, Q.-Q. Jiang, and S.-Z. Yang,
Thermodynamics of five-dimensional static three-charge STU black holes with squashed horizons,
\href{https://doi.org/10.1016/j.physletb.2013.08.019}
{\PLB \textbf{726}, 404 (2013)}.

\bibitem{JHEP1103033}
D. Brecher, U.H. Danielsson, J.P. Gregory, and M.E. Olsson,
Rotating black holes in a G\"odel universe,
\href{https://doi.org/10.1088/1126-6708/2003/11/033}
{\JHEP \textbf{11} (2003) 033}.

\bibitem{CQG29-085006}
S. Giusto and R. Russo,
Adding new hair to the 3-charge black ring,
\href{https://doi.org/10.1088/0264-9381/29/8/085006}
{\CQG \textbf{29}, 085006 (2012)}.

\bibitem{JHEP0226252}
D. Wu and S.-Q. Wu,
Four-charge static non-extremal black holes in the five-dimensional $\mathcal{N}=2$, $STU-W^2U$ supergravity,
\href{https://doi.org/10.1007/JHEP02(2026)252}
{\JHEP \textbf{02} (2026) 252}.

\bibitem{EPJC86-187}
D. Wu and S.-Q. Wu,
Thermodynamics and topological classifications of static non-extremal four-charge AdS black hole
in the five-dimensional $\mathcal{N}=2$, $STU-W^2U$ gauged supergravity,
\href{https://doi.org/10.1140/epjc/s10052-026-15379-8}
{\EPJC \textbf{86}, 187 (2026)}.

\bibitem{EPJC86-635}
D. Wu and S.-Q. Wu,
Static four-charge squashed black hole in five-dimensional $STU-W^2U$ supergravity and its thermodynamics,
\href{https://doi.org/10.1140/epjc/s10052-026-15868-w}
{\EPJC \textbf{86}, 635 (2026)}.

\bibitem{JHEP0919079}
D. Cassani and L. Papini,
The BPS limit of rotating AdS black hole thermodynamics,
\href{https://doi.org/10.1007/JHEP09(2019)079}
{\JHEP \textbf{09} (2019) 079}.

\bibitem{PRL28-1082}
J. W. York, Role of conformal three-geometry in the dynamics of gravitation,
\href{https://doi.org/10.1103/PhysRevLett.28.1082}
{\PRL \textbf{28}, 1082 (1972)}.

\bibitem{PRD15-2752}
G. W. Gibbons and S. W. Hawking, Action integrals and partition functions in quantum gravity,
\href{https://doi.org/10.1103/PhysRevD.15.2752}
{\PRD \textbf{15}, 2752 (1977)}.

\bibitem{NPB756-86}
T. Wang, A rotating Kaluza-Klein black hole with squashed horizons,
\href{https://doi.org/10.1016/j.nuclphysb.2006.09.001}
{\NPB \textbf{756}, 86 (2006)}.

\end{thebibliography}
\end{document}